\documentclass[aps,prl,reprint,superscriptaddress,amsmath,amssymb,floatfix]{revtex4-2}
\usepackage{graphicx}
\usepackage{bm}
\usepackage[colorlinks=true,linkcolor=blue,citecolor=blue,urlcolor=blue]{hyperref}

\begin{document}
\title{Strong Matter–Matter Interaction Driven by Attosecond Relativistic Electron Beams}

\author{Federico Vismarra}
\email{fvismarr@slac.stanford.edu}
\affiliation{SLAC National Accelerator Laboratory, Menlo Park, California 94025, USA}
\affiliation{Stanford PULSE Institute, SLAC National Accelerator Laboratory, Menlo Park, California 94025, USA}

\author{Veronica Guo}
\affiliation{SLAC National Accelerator Laboratory, Menlo Park, California 94025, USA}
\affiliation{Department of Applied Physics, Stanford University, Stanford, California 94305, USA}

\author{Filip Salbrink}
\affiliation{Department of Physics, Lund University, SE-221 00 Lund, Sweden}

\author{Jinseo Park}
\affiliation{SLAC National Accelerator Laboratory, Menlo Park, California 94025, USA}

\author{River Robles}
\affiliation{SLAC National Accelerator Laboratory, Menlo Park, California 94025, USA}
\affiliation{Department of Physics, Friedrich-Alexander-Universit\"at Erlangen-N\"urnberg, 91058 Erlangen, Germany}

\author{James Cryan}
\affiliation{SLAC National Accelerator Laboratory, Menlo Park, California 94025, USA}
\affiliation{Stanford PULSE Institute, SLAC National Accelerator Laboratory, Menlo Park, California 94025, USA}

\author{Jan Marcus Dahlstr\"om}
\affiliation{Department of Physics, Lund University, SE-221 00 Lund, Sweden}

\author{Agostino Marinelli}
\affiliation{SLAC National Accelerator Laboratory, Menlo Park, California 94025, USA}

\author{David Cesar}
\email{dcesar@slac.stanford.edu}
\affiliation{SLAC National Accelerator Laboratory, Menlo Park, California 94025, USA}

\date{\today}

\begin{abstract}
The passage of charged particles through matter has traditionally been described in terms of single-particle cross sections. Here, we show that successive virtual-photon exchanges with a dense relativistic electron bunch can drive coherent, nonlinear atomic dynamics. We describe this regime of strong matter–matter interaction by extending the semiclassical framework of strong-field laser–matter physics to relativistic charged-particle beams. Attosecond electron bunches can generate unipolar electric fields approaching atomic strengths, with virtual-photon spectra extending from terahertz to ultraviolet frequencies. Numerical solutions of the time-dependent Schrödinger equation predict ionization probabilities exceeding first-order predictions by more than two orders of magnitude and substantially surpassing quasistatic estimates. We interpret this as coherent nonadiabatic ionization by unipolar pulses, a hitherto inaccessible regime of strong-field ionization in which coherent bound-state transitions assist tunneling ionization.

\end{abstract}

\maketitle
\newpage

\vspace{1.5em}
Strong electromagnetic fields can drive atomic and molecular excitation and ionization beyond the perturbative regime.
Lasers have provided a powerful route to this regime, enabling nonlinear and strong-field physics~\cite{agostini_free-free_1979}, ultrafast spectroscopy \cite{zewail_femtochemistry_2000}, and attosecond science~\cite{borrego-varillas_attosecond_2022}. These light--mater interactions are naturally described semi-classically, meaning that the electromagnetic field is treated classically, while the electronic response evolves quantum mechanically.

Relativistic charged particles interacting with matter have traditionally been treated within scattering theory, in terms of transition amplitudes between asymptotic initial and final states and corresponding cross sections \textit{per projectile} \cite{aumayr_roadmap_2019}.  For sufficiently dense beams, however, the interaction becomes governed by the collective electromagnetic field of the projectiles rather than by individual scattering events.

Such collective fields are well-known from electrostatics and in accelerator and beam physics, where, for example, they underpin the physics of space-charge, wakefield excitation, and coherent radiation generation \cite{chao_physics_1993,lindstrom_beam-driven_2026,pellegrini_physics_2016}. In contemporary free electron laser (FEL) and collider facilities, these collective fields reach \(10-100~\mathrm{GV/m}\) within a few femtoseconds $10-100~\mathrm{kA}$ current spikes \cite{duris_tunable_2019,schneidmiller_generation_2026,emma_experimental_2025}.
Next-generation compression schemes aim to produce attosecond electron bunches with electromagnetic transients approaching atomic units of time and electric-field strength  \cite{emma_terawatt_2021}.

Shaped relativistic electron bunches have been proposed as drivers of ultrafast quantum dynamics, with semiclassical calculations illustrating how their collective fields act on model materials~\cite{cesar_ultrafast_2023}. In coherent impact ionization (CII), first-order ionization amplitudes driven by different electrons in the bunch add coherently, enhancing the effective ionization cross section~\cite{kim_coherent_2026,voitkiv_probing_2026}.
However, due to the intense nature of such compressed bunches, we predict that the collective response can coherently drive excitation and ionization pathways far beyond first-order perturbation theory.

\begin{figure}[htb!]
    \centering
    \includegraphics[width=\columnwidth]{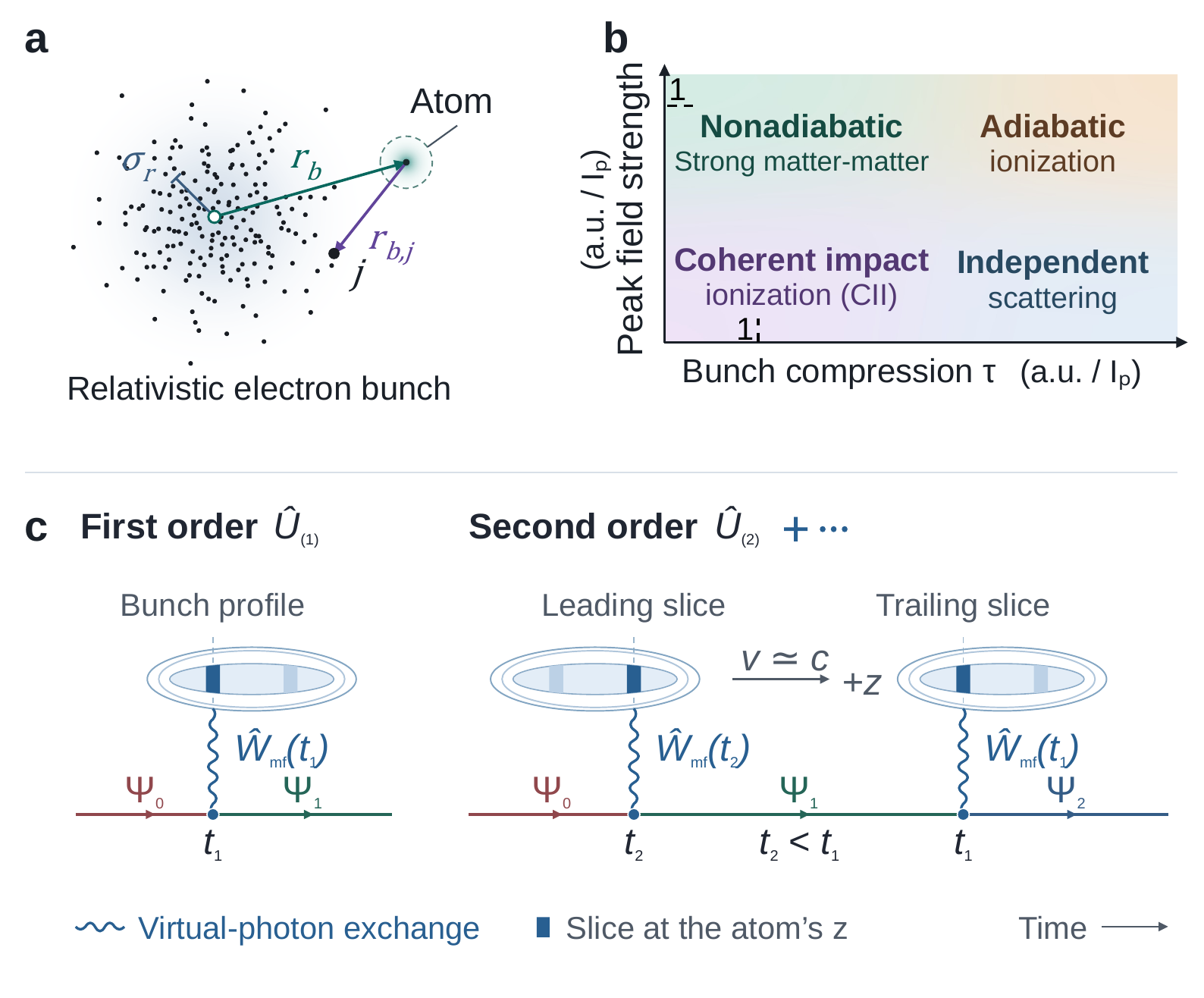}
    \caption{(a) Geometry of an ultrarelativistic electron bunch interacting with an atomic target. (b) Schematic parameter space of beam--matter interactions, distinguishing independent-projectile scattering, coherent impact ionization (CII), adiabatic ionization, and nonadiabatic strong matter--matter interaction. (c) Time-ordered diagrams illustrating field-free atomic propagation and successive interactions with the collective bunch field through virtual-photon exchanges.}
    \label{fig:DYsonSketch}
\end{figure}

In this Letter, we investigate the strong-field mechanisms by which bright, compressed ultrarelativistic electron bunches excite and ionize atoms, a regime we term \textit{strong matter--matter interaction}. Using a helium-calibrated one-dimensional time-dependent Schr\"odinger equation (TDSE) model benchmarked against three-dimensional time-dependent configuration-interaction singles (TDCIS) calculations for helium \cite{greenman_implementation_2010, bertolino_thomas-reiche-kuhn_2022}, we show that intense attosecond unipolar spikes produce ionization well above first-order perturbative and quasistatic predictions \cite{remme_phenomenological_2025}. This discrepancy matters for accelerator and plasma modeling, where particle-in-cell simulations commonly rely on quasistatic ADK tunneling ionization rates \cite{golovanov_formula_2020,mironov_strong-field_2025}.
We highlight how strong matter-matter interaction can be interpreted  as a crossover regime in which nonadiabatic tunneling meets resonant multiphoton physics---a unipolar parameter regime that can not be engineered by conventional laser pulses.\\\\
Consider an atomic target interacting with a beam of $N_e$ ultra-relativistic electrons (e-beam) propagating along the $z$ axis at velocity $v\simeq c$ (GeV-scale). Each electron follows a trajectory characterized by a transverse impact-parameter vector $\bm{r}_{b,j}$, directed from the atomic nucleus toward the projectile trajectory [Fig.~\ref{fig:DYsonSketch}(a)].
While sporadic sub-atomic encounters can drive high-energy electrodynamic processes familiar from particle physics, here we focus on frequent "distant" collisions which drive atomic transitions across a large footprint. In this regime, projectile recoil and deflection can be neglected, and the interaction is described within the Weizs\"{a}cker--Williams equivalent-photon approximation, which represents the electromagnetic field of each passing electron as a spectrum of virtual photons \cite{seltzer_cross_1988}.
\\
Within this approximation, we can extend the semiclassical framework of strong-field laser--matter physics to e-beam--matter interactions by introducing the collective Li\'enard--Wiechert potentials into the atomic Hamiltonian through minimal coupling \cite{yudin_unitary_1991}. For a given bunch realization $h$, we obtain:
\begin{equation}
\begin{aligned}
\hat H_h(t) &= \hat H_0+\hat W_h(t), \qquad
\hat H_0=\frac{\hat{\bm p}^{\,2}}{2}+V_{\rm SAE}(\bm\xi),\\
\hat W_h(t) &=
\frac{1}{2}\left(
\hat{\bm p}\cdot\bm A_h+
\bm A_h\cdot\hat{\bm p}
\right)
+\frac{\bm A_h^2}{2}-\phi_h,
\end{aligned}
\label{eq:full_hamiltonian1}
\end{equation}
where $\bm A_h(\{\bm r_j\})=\sum_j\bm A_j$ and $\phi_h(\{\bm r_j\})=\sum_j\phi_{j}$ are the total beam potentials and $\bm\xi$ is the active-electron coordinate relative to the nucleus and $V_{\rm SAE}$ the effective electron--core potential (see End Matter).

Rather than tracking individual electrons, across bunch realizations, $\{\bm r_j\}_h$, we separate the collective mean field, $\langle\cdot\rangle$, from stochastic fluctuations associated with beam granularity. Expressed in terms of the e-beam electric field perceived at position, $\bm r_b$, defined from the e-beam center in the rest-frame:
\begin{equation}
\bm E_h(\bm r_b,t)
=\langle\bm E(\bm r_b,t)\rangle+\delta\bm E_h(\bm r_b,t).
\label{eq:collective_propagator}
\end{equation}

Furthermore, the stochastic component $\delta$ can be dropped whenever we evaluate the field far enough away from any individual electron.
More generally, we can characterize this limit at a virtual photon frequency of $\omega$ by tracking the normalized standard deviation of the field where:
\begin{equation}
V(\bm r_b,\omega)=
\left[
\frac{\langle|\tilde{\bm E}_h(\bm r_b,\omega)|^2\rangle}
{|\langle\tilde{\bm E}_h(\bm r_b,\omega)\rangle|^2}-1
\right]^{1/2}.
\label{eq:field_fluctuations}
\end{equation}
and $\tilde{\bm E}_h=\mathcal F_t[\bm E_h](\bm r_b,\omega)$ (see Supplemental Material for derivation~\cite{supplemental_material}). For $V<<1$, the mean-field description dominates the intraction.

Since for the GeV-scale bunches considered here, the longitudinal electric field and magnetic coupling to the non-relativistic atomic electron are negligible, and since the mean transverse electric field varies weakly over atomic dimensions, its interaction with matter is described by the length-gauge electric-dipole term:
\begin{equation}
\begin{aligned}
&\hat W_h(\bm \xi,\bm r_b,t)=\hat W_{\rm mf}+\delta\hat W_h,\\
&\hat W_{\rm mf}(\bm \xi,\bm r_b,t)= \bm\xi\cdot\langle{\bm E}(\bm r_b,t)\rangle,\\
\end{aligned}
\label{eq:mean_field_hamiltonian}
\end{equation}
When the mean field dominates, the atomic evolution is driven by the mean-field Hamiltonian, $\hat H_{\rm mf}=\hat H_0+\hat W_{\rm mf}$ at
the transverse position $\bm r_b$:
\begin{equation}
|\Psi_{\bm r_b}(t)\rangle
=\hat U_{\rm mf}(t,t_0;\bm r_b)
|\Psi_{\bm r_b}(t_0)\rangle.
\label{eq:mean_field_evolution}
\end{equation}
It is easy to show that this unitary evolution reconciles with the first-order scattering formalism by expanding the propagator in a Dyson series \cite{mulser_high_2010}:
\begingroup\small
\begin{align}
 \hat U_{\rm mf}(t,t_0)
={}&
\overbrace{
\hat U_0(t,t_0)
}^{\smash{\hat U_{(0)}}}
\overbrace{
-i\int_{t_0}^{t}dt_1\,
\hat U_0(t,t_1)
\hat W_{\rm mf}(t_1)
\hat U_0(t_1,t_0)
}^{\smash{\hat U_{(1)}}}
\nonumber\\[-0.5ex]
&\hspace{-5.45em}
\overbrace{
-\int_{t_0}^{t}dt_1
\int_{t_0}^{t_1}dt_2\,
\hat U_0(t,t_1)
\hat W_{\rm mf}(t_1)
\hat U_0(t_1,t_2)
\hat W_{\rm mf}(t_2)
\hat U_0(t_2,t_0)
}^{\smash{\hat U_{(2)}}}
\nonumber\\[-0.5ex]
&+\hat U_{(3)}+\cdots .
\label{eq:dyson_expansion}
\end{align}
\endgroup
Here, $\hat U_{(0)}$ describes field-free evolution, while $\hat U_{(1)}$ gives the linear response.
At first order, the coherent mean-field contribution recovers conventional single-projectile scattering in the independent-projectile limit:
\begin{equation}
\frac{d\sigma_j}{d\omega}
=
\frac{dn_{\gamma,j}}{d\omega}
\,\sigma_{\rm PE}(\omega).
\label{eq:equivalent_photon_ionization}
\end{equation}
The equivalent virtual-photon spectrum $dn_{\gamma,j}/d\omega$ is defined in the End Matter.
More interesting are the higher-order terms, which encodes the nonlinear interaction. For instance, the second-order term, $\hat U_{(2)}$, describes two successive interactions with the electron bunch, including multiphoton pathways via intermediate atomic states [Fig.~\ref{fig:DYsonSketch}(c)]. Weak interactions admit a low-order perturbative treatment, whereas slowly varying strong fields may be described by quasistatic rates.
However, for sufficiently intense, rapidly varying fields, neither approximation is generally adequate, motivating the full time-dependent treatment developed below [Fig.~\ref{fig:DYsonSketch}(b)].

To establish how such fields arise from experimentally accessible beam parameters, we consider a Gaussian transverse current profile, $J_z(r_b,t)=I(t)(2\pi\sigma_r^2)^{-1}\exp[-r_b^2/(2\sigma_r^2)]$.
In the ultrarelativistic current-slice limit, Maxwell's equations give the ensemble-averaged transverse field magnitude~\cite{jackson_classical_1999} (see Supplemental Material~\cite{supplemental_material}),
\begin{equation}
\langle E_r(r_b,t)\rangle =
\frac{I(t)}{2\pi\epsilon_0 c\,r_b}
\left[
1-\exp\left(-\frac{r_b^2}{2\sigma_r^2}\right)
\right].
\label{eq:radial_space_charge_field}
\end{equation}
where, $I(t)$ is the bunch-current magnitude and $\sigma_r$ its transverse rms width. At any fixed position off axis, the transverse field follows $I(t)$ without reversing direction, delivering a net impulse~\cite{jones_ionization_1993,cesar_ultrafast_2023}. Compressing the current profile to subfemtosecond durations thus enables the generation of attosecond unipolar fields.

For example, a $10$-GeV electron bunch with a subfemtosecond current spike reaching $100~\mathrm{kA}$, a peak current comparable to those demonstrated at FACET-II~\cite{emma_experimental_2025}, would generate a peak transverse field of $E_{\rm pk}\simeq270~\mathrm{GV/m}$ ($0.53$~a.u.) when focused to $\sigma_r=10~\mu\mathrm{m}$, corresponding to an equivalent peak intensity of $\mathcal{I}_0=\epsilon_0 c E_{\rm pk}^2/2\simeq10^{16}~\mathrm{W/cm^2}$.

\begin{figure}[htb!]
\centering
\includegraphics[width=0.8\columnwidth]{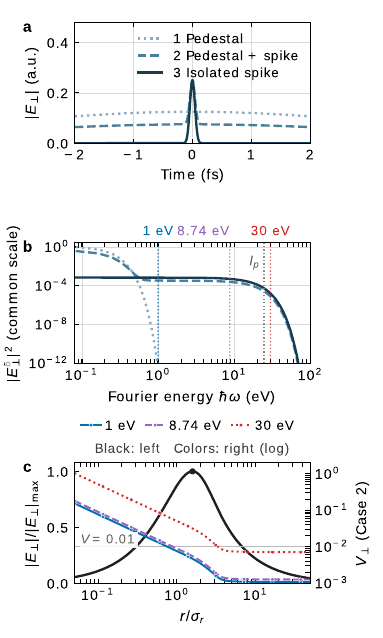}
  \caption{Collective fields of $10$-GeV electron bunches with transverse rms width $\sigma_r=14.14~\mu\mathrm{m}$.
    (a) Transverse fields near $r_b=1.585\,\sigma_r$ for the pedestal (Case~1), pedestal plus spike (Case~2), and isolated spike (Case~3). The current-profile FWHMs are $8.33$~fs for the pedestal and $100$~as for the spike. The peak currents are $33.6$, $67.2$, and $67.2$~kA, with total charges of $298$, $184$, and $7.15$~pC, respectively. The Case~2 pedestal and spike contribute $30\%$ and $70\%$ of the peak current. The peak fields are $0.125$, $0.25$, and $0.25$~a.u.
    (b) Positive-frequency squared mean-field spectra,
    $|\langle\widetilde E_r(r_b,\omega)\rangle|^2$,
    on a common scale. The gray guide marks the ionization
    threshold $I_p=24.59$~eV, while the colored guides mark
    $1$, $8.74$, and $30$~eV.
    The spectral power mean of the isolated spike is $8.74$~eV.
    (c) Normalized peak transverse mean field (black, left axis)
    and relative rms field fluctuations $V_\perp(r_b,\omega)$
    for Case~2 at the three energies indicated in (b)
    (color, right axis). The horizontal guide marks
    $V_\perp=0.01$.}
    \label{fig:eBeamFields}
\end{figure}

To investigate how attosecond compression shapes the atomic dynamics governed by Eq.~\eqref{eq:mean_field_evolution}, we compare three prototypical unipolar fields [Fig.~\ref{fig:eBeamFields}(a)]. An $8.33$-fs Gaussian pedestal (Case~1) produces a peak field of $64.3~\mathrm{GV/m}$. Superimposing a $100$-as spike on a weaker pedestal of $38.6~\mathrm{GV/m}$ raises the peak field to $128.6~\mathrm{GV/m}$ (Case~2), as for an isolated $100$-as spike (Case~3).

The pedestal spectrum lies predominantly below the ionization threshold, whereas both spike-containing profiles extend above it [Fig.~\ref{fig:eBeamFields}(b)].
We characterize the nonadiabaticity of the interaction using a duration-based analogue of the Keldysh parameter, $\gamma_e$~\cite{keldysh_ionization_1965} (see End Matter). At the reference fields, $\gamma_e\simeq0.074$ for the pedestal and $3.06$ for the isolated spike, spanning the transition from quasistatic ionization to fast barrier switching~\cite{ivanov_anatomy_2005}.

Near the field maximum at $r_b\simeq1.585\,\sigma_r$ [Fig.~\ref{fig:eBeamFields}(c)], relative field fluctuations are small at all three frequencies shown ($V\ll1$). Closer to the axis, the mean field weakens and stochastic fluctuations become comparable to it ($V\approx1$). Farther out, relative fluctuations remain small, but the decreasing field strength suppresses ionization. We therefore focus on the annular region of strongest collective ionization around the region where the mean field approximation holds, where plasma formation is expected to be most pronounced.

To determine when ionization departs from the first-order description, we vary $E_{\rm pk}$ at fixed pulse shape. Through Eq.~\eqref{eq:radial_space_charge_field}, this scan also determines the radial dependence of ionization wherever the mean-field approximation holds (see Supplemental Material~\cite{supplemental_material}). For each field strength, we solve the TDSE for a helium-calibrated one-dimensional soft-core single-active-electron target ($I_p=0.9037$~a.u.). The ionization probability is one minus the total final
bound-state population.

For a consistent comparison, we evaluate CII~\cite{kim_coherent_2026} using the same atomic dipole matrix elements and bunch field. As demonstrated in the End Matter [Fig.~\ref{fig:em_cii_ww_dyson}], this recovers exactly the first-order Dyson contribution $\hat U_{(1)}$. At fixed pulse shape, the corresponding ionization probability scales as $P_{\rm CII}\propto E_{\rm pk}^2\propto\mathcal{I}_0$.

\begin{figure}[htb!]
    \centering
    \includegraphics[width=1\columnwidth]{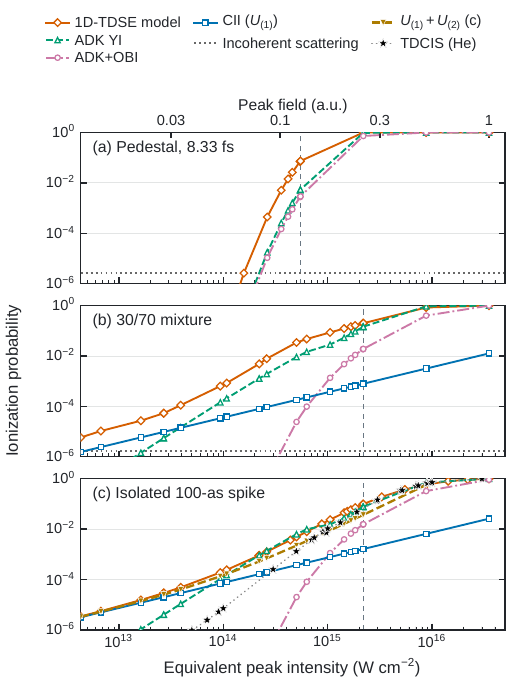}
    \caption{Ionization probability versus equivalent peak intensity
    (bottom axis) and peak electric field (top axis) for
    (a) the pedestal, (b) the pedestal plus spike, and
    (c) the isolated spike.
    The 1D TDSE results (orange) are compared with the adapted
    Yudin--Ivanov rate (green), ADK+OBI rate (pink),
    first-order CII (blue), and incoherent electron scattering
    (gray dotted lines).
    In (c), the gold curve includes the first two Dyson terms,
    $\hat U_{(1)}+\hat U_{(2)}$, while black symbols show the
    three-dimensional TDCIS results for helium.
    Vertical dashed lines indicate the reference peak fields
    of Fig.~\ref{fig:eBeamFields}(a).}
    \label{fig:ionization_regimes}
\end{figure}

Figure~\ref{fig:ionization_regimes} reveals substantial departures from this first-order scaling. For the pedestal (Case~1), the negligible spectral weight above $I_p$ suppresses completely first-order ionization, while TDSE predicts a steep increase in ionization with field strength up to complete ionization, i.e., saturation. For the two spike-containing profiles (Cases~2 and~3), the discrepancy between CII and the TDSE grows rapidly with increasing field strength. At $E_{\rm pk}=0.25$~a.u., the TDSE predicts approximately $20\%$ and $10\%$ ionization for Cases~2 and~3, exceeding CII predictions by factors of $250$ and $60$, respectively. Remarkably, CII predicts twice as much ionization for the isolated spike, whereas the TDSE predicts twice as much for the mixed pulse at the same peak field. Three-dimensional TDCIS calculations for helium generally agrees with the trend captured by TDSE exhibiting a pronounced nonlinear increase in ionization for the isolated spike [Fig.~\ref{fig:ionization_regimes}(c)].

A central challenge for particle-in-cell simulations~\cite{bruhwiler_particle--cell_2003} is to capture this nonlinear response within an instantaneous-rate description. Conventional quasistatic ADK rates with over-barrier corrections (ADK+OBI)~\cite{remme_phenomenological_2025} drastically underestimate the ionization yield, as they neglect the finite response time of the atom.
To account for nonadiabaticity, we adapt the Yudin--Ivanov (YI) sub-cycle ionization rate \cite{yudin_nonadiabatic_2001}, treating the unipolar spike approximately as an isolated ultraviolet half-cycle. The effective frequency $\omega_{\rm eff}$ is set by the positive-frequency spectral power mean of the isolated spike for Cases~2 and 3, and of the pedestal for Case~1 (see Supplemental Material~\cite{supplemental_material}).

For the slowly varying pedestal (Case~1), both rate models capture the steep intensity dependence of
ionization but underestimate the peak yield. In Cases~2 and~3, the attosecond spike reshapes the
potential barrier on a timescale shorter than the characteristic tunneling time, driving a nonadiabatic
atomic response. In this regime, the adapted YI rate reproduces both the TDSE yields and the radial extent of ionization more accurately than ADK+OBI (see Sec.~S5 of the Supplemental Material~\cite{supplemental_material}). This improvement is particularly relevant for particle-in-cell simulations, where the radial ionization profile determines the initial plasma density distribution
in a uniform gas.

To investigate the microscopic origin of the nonlinear enhancement, we focus on the isolated spike (Case~3). Remarkably, including the second-order Dyson term $\hat U_{(2)}$ captures the transition from linear to nearly quadratic intensity scaling, reproducing the TDSE ionization yields within a factor of three over more than three decades in intensity [Fig.~\ref{fig:ionization_regimes}(c)].

\begin{figure}[htb!]
    \centering
    \includegraphics[width=0.9\columnwidth]{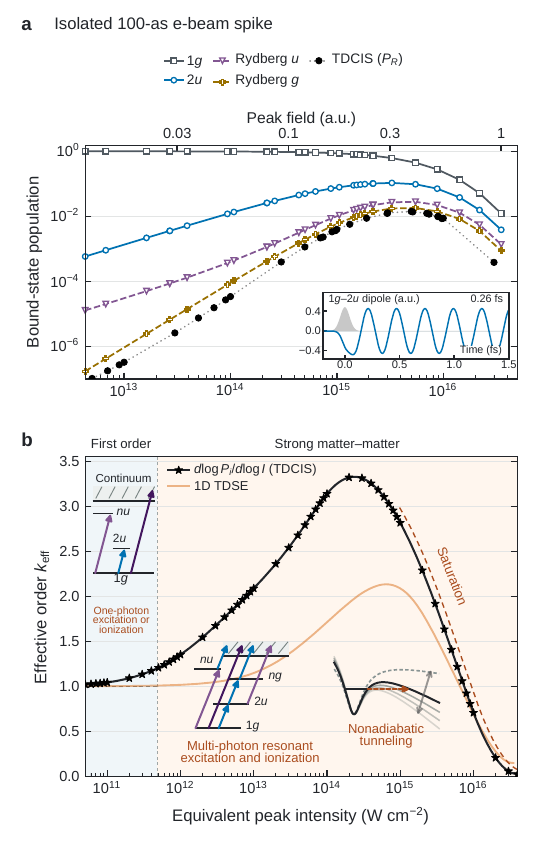}
    \caption{Bound-state excitation and nonlinear ionization driven
    by the isolated 100-as spike (Case~3).
    (a) Final populations of the ground state ($1g$), first
    excited state ($2u$), and higher Rydberg states of even
    ($g$) and odd ($u$) parity in the 1D TDSE model.
    Black symbols show the total excited bound-state population
    $P_R$ from helium TDCIS calculations.
    The inset shows the post-pulse $1g$--$2u$ dipole oscillation
    at $E_{\rm pk}=0.25$~a.u., with a period of $0.26$~fs.
    (b) Effective interaction order $k_{\mathrm{eff}}$
    [Eq.~\eqref{eq:keff}] for the 1D TDSE (orange) and
    TDCIS (black) ionization yields.
    Shaded regions distinguish first-order ionization from
    strong matter--matter interaction.
    Schematics illustrate single-photon excitation and
    ionization, resonant multiphoton pathways, and
    nonadiabatic tunneling. At high intensities,
    $k_{\mathrm{eff}}$ approaches zero as ionization saturates.}
        \label{fig:wavepacket_tdse}
\end{figure}

The substantial second-order contribution for the isolated attosecond spike motivates a closer examination of bound-state excitation. Figure~\ref{fig:wavepacket_tdse}(a) shows the final bound-state populations as a function of peak intensity. The ground state ($1g$) dominates at low intensities, while the population of the first excited state ($2u$) reaches about $11\%$ near $3.3\times10^{15}$~W/cm$^2$.
Higher-lying Rydberg states of both parities are also populated. At higher intensities, the bound-state populations decrease as ionization dominates. The post-pulse dipole oscillation in the inset reveals a coherent $1g$--$2u$ superposition.

The helium TDCIS calculations, for which we sum the populations of all excited bound states (black symbols), reproduce the characteristic rise and subsequent depletion of the Rydberg population. Furthermore, at $10^{16}$~W/cm$^2$, where the TDCIS calculations predict $70\%$ ionization of neutral helium, an independent TDSE calculation for $\mathrm{He}^{+}$ exposed to the same spike shows that approximately $97\%$ of its ground-state population survives [Fig.~S1 of the Supplemental Material~\cite{supplemental_material}], supporting a predominantly single-electron description of the ionization process.

To quantitatively characterize the nonlinear response, we introduce an effective interaction order,
\begin{equation}
    k_{\mathrm{eff}}=
    \frac{d\ln P_{\rm ion}}{d\ln\mathcal{I}_{\rm eq}},
    \label{eq:keff}
\end{equation}
which reduces to the perturbative order $k$ when $P_{\rm ion}\propto\mathcal{I}_{\rm eq}^{k}$. Figure~\ref{fig:wavepacket_tdse}(b) shows the transition from first-order ionization ($k_{\mathrm{eff}}\simeq1$) to strongly nonlinear dynamics, with $k_{\mathrm{eff}}$ reaching approximately 2 and 3.5 in the 1D TDSE and TDCIS calculations, respectively, before approaching zero as ionization saturates. The nearly quadratic scaling obtained with the 1D TDSE is consistent with the substantial contribution of the second-order Dyson term identified in Fig.~\ref{fig:ionization_regimes}(c).

The different effective orders reflect the sensitivity of the nonlinear response to the atomic level structure. The lowest dipole-allowed excitation in helium, $1s^2\,{}^1S\to1s2p\,{}^1P^\circ$, lies at $21.22$~eV, compared with the $15.91$~eV gap of the 1D model. The larger spectral overlap with the first excited state in the 1D model favors resonant intermediate-state excitation, whereas nonadiabatic field-driven ionization may play a comparatively stronger role in helium.

The underlying mechanisms are illustrated in Fig.~\ref{fig:wavepacket_tdse}(b). Beyond direct ionization from the ground state, successive interactions with the collective field can resonantly populate odd-parity excited states and subsequently couple them to even-parity bound states or continuum states. In helium, these pathways include excitation through $np$ states to $ns$ and $nd$ states. Simultaneously, the collective field tilts the binding potential, reducing the barrier for nonadiabatic tunneling from excited states. The interplay between these mechanisms provides a general picture of strong matter--matter interaction, whose quantitative manifestation depends on the electronic structure of the target.

In conclusion, we identify a regime of strong matter--matter interaction in which the collective field of an attosecond relativistic electron bunch drives coherent nonlinear atomic dynamics. Successive interactions with the bunch field can enhance ionization by more than two orders of magnitude relative to first-order CII.
For accelerator and plasma physics, these results demonstrate the limitations of quasistatic ionization rates commonly used in particle-in-cell simulations~\cite{golovanov_formula_2020,mironov_strong-field_2025}, with implications for plasma wakefield acceleration~\cite{oconnell_plasma_2006,martinez_de_la_ossa_high-quality_2013,zhang_generation_2024}, beam diagnostics~\cite{tarkeshian_transverse_2018,tzoganis_non-invasive_2014,denham_single-shot_2024}, and residual ion instabilities~\cite{raubenheimer_fast_1995,wang_effect_2015}. For ultrafast science, compressed relativistic electron bunches offer access to a regime of strong-field dynamics inaccessible with conventional laser pulses: attosecond unipolar driving at near-atomic field strengths. In multielectron atoms and molecules, such sudden ionization may also prepare coherent superpositions of residual ionic states, initiating electronic dynamics such as charge migration~\cite{worner_charge_2017}. Shaping the collective field of these bunches~\cite{cesar_ultrafast_2023,voitkiv_probing_2026} opens a route toward controlling ionization and coherent electronic motion through matter--matter interactions.

\subsection{Acknowledgments}
This work is supported by the US Department of Energy, Office of Science, Office of Basic Energy Sciences under contract no. DE-AC02-76SF00515.
VG ackowledges support from the Stanford Graduate Fellowship.
JMD acknowledges support from the Knut and Alice Wallenberg Foundation (Grant No. 2024.0212) and the Swedish Research Council (Grant No. 2024-04247).\\
GPT-6 Astra and Claude Opus 5.5 assisted with workflow organization, automated python figure editing, and the automation of pre-existing legacy codes for 1D-TDSE.

\subsection{Data Availability Statement}
The numerical data underlying the findings of this article, together with the simulation input files and author-developed scripts used to generate the results, are available from the authors upon reasonable request.
\bibliography{PRL_references}

\section*{End Matter}

\subsection{Quantum models}

\emph{One-dimensional TDSE.}---In atomic units, the active electron
is propagated along the local field direction according to
\begin{equation}
 i\partial_t\psi=\left[-\tfrac12\partial_x^2
 -\frac{1}{\sqrt{x^2+a^2}}+xE_r(r_b,t)\right]\psi .
 \label{eq:tdse_lund_softcore}
\end{equation}
On the reference grid (2049 interior points), $a=0.696238\,a_0$
reproduces the helium ionization potential, $I_p=0.903724$ a.u.
The final ionization probability is
$P_{\rm ion}=1-\sum_{E_n<0}|\langle n|\psi(t_f)\rangle|^2$.

\emph{Three-dimensional helium.}---We solve the TDSE in the
time-dependent configuration-interaction singles (TDCIS)
approximation~\cite{greenman_implementation_2010,bertolino_thomas-reiche-kuhn_2022}.
The ionization yield obtained from final bound-state populations
agrees with the time-integrated outward flux. Details of the
propagation, population analysis, and independent $\mathrm{He}^+$
benchmark are given in the Supplemental Material~\cite{supplemental_material}.
Correlated double ionization is outside the singles approximation.

\subsection{Collective fields and virtual photons}

In the Lorenz gauge and Gaussian units, the transverse field of a
relativistic electron is
\begin{equation}
 \mathbf E_{\perp,1}(\mathbf k,\omega)
 =i\mathbf k_\perp\frac{2e}{\epsilon(\omega)}
 \frac{\delta(\omega-\mathbf k\cdot\mathbf v)}
 {k_\perp^2+k_z^2-\epsilon(\omega)\omega^2/c^2},
 \label{eq:em_single_field}
\end{equation}
where $e$ is the positive elementary charge and $\epsilon(\omega)=1$
in vacuum. For $N$ independently sampled electrons, the ensemble-averaged
transverse field is
$\langle\mathbf E_\perp(\mathbf k,\omega)\rangle
=N F(\mathbf k)\mathbf E_{\perp,1}(\mathbf k,\omega)$,
where $F(\mathbf k)=\langle e^{-i\mathbf k\cdot\mathbf r_0}\rangle$
is the bunch form factor. The relative rms fluctuation in Fourier space is
\begin{equation}
 V(\mathbf k)=\sqrt{\frac{1-|F(\mathbf k)|^2}{N|F(\mathbf k)|^2}}.
 \label{eq:em_form_factor_variance}
\end{equation}
For a round Gaussian bunch,
$F(\mathbf k)=\exp[-(\sigma_r^2 k_\perp^2+\sigma_z^2 k_z^2)/2]$.
At a given atomic position, the corresponding real-space criterion
is Eq.~\eqref{eq:field_fluctuations}; its evaluation from the
single-electron fields is detailed in the Supplemental Material~\cite{supplemental_material}.

\begin{figure}[htbp!]
 \centering
 \includegraphics[width=0.9\columnwidth]{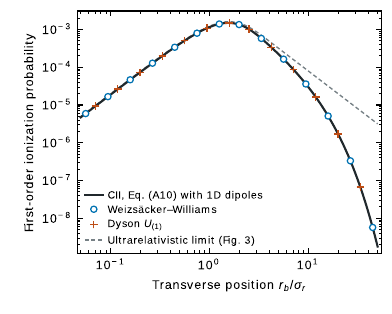}
 \caption{First-order ionization probability versus transverse position for
 the isolated 100-as spike (Case~3). CII (solid line), the
 Weizs\"acker--Williams calculation (circles), and the first Dyson term
 (crosses) agree to within $3\times10^{-7}$ relative over the plotted
 range. At $r_b=1.585\,\sigma_r$ all three give $1.498\times10^{-3}$.
 The dashed curve uses the local-slice field of
 Fig.~\ref{fig:ionization_regimes} for the same bunch and target and gives
 $1.614\times10^{-3}$ at this position.}
 \label{fig:em_cii_ww_dyson}
\end{figure}

The time-domain current-slice limit requires
$\sigma_r/\gamma_b\ll\sigma_z$ near the field maximum;
the corresponding frequency-resolved condition at the atom is
$\omega r_b\ll\gamma_b v$. For a Gaussian current
profile of charge magnitude $Q$ and rms duration $\sigma_t$, the
symmetric temporal Fourier transform of
Eq.~\eqref{eq:radial_space_charge_field} gives
\begin{equation}
\begin{aligned}
 \langle\tilde E_r(r_b,\omega)\rangle
 &=\frac{Q}{(2\pi)^{3/2}\epsilon_0 c r_b}
 e^{-\omega^2\sigma_t^2/2}\\
 &\quad\times\left[1-e^{-r_b^2/(2\sigma_r^2)}\right].
\end{aligned}
\label{eq:em_slice_spectrum}
\end{equation}
The local coherent equivalent-photon density ($\omega>0$) is
\begin{equation}
 \frac{d^3 n_{\gamma,\mathrm{coh}}}{d\omega\,d^2r_b}
 \simeq\frac{2\epsilon_0 c}{\hbar\omega}
 |\langle\tilde E_r(r_b,\omega)\rangle|^2 .
 \label{eq:em_coherent_photons}
\end{equation}
The full ensemble-averaged spectrum includes fluctuations, replacing
$|\langle\tilde E_r\rangle|^2$ by $\langle|\tilde E_r|^2\rangle$.
For a single projectile, integration of the corresponding spectral
fluence divided by $\hbar\omega$ over distant impact parameters
provides $dn_{\gamma,j}/d\omega$ in
Eq.~\eqref{eq:equivalent_photon_ionization}.

\emph{First-order ionization.}---Using the same atomic dipole
matrix elements and bunch fields, we evaluate the CII expression
of Kim \emph{et al.}~\cite{kim_coherent_2026}, the
Weizs\"acker--Williams equivalent-photon description, and the
first-order Dyson term for the 1D target. Their agreement
[Fig.~\ref{fig:em_cii_ww_dyson}] establishes a common first-order
reference for the nonlinear response in
Fig.~\ref{fig:ionization_regimes}. The numerical implementation
is detailed in the Supplemental Material~\cite{supplemental_material}.

\subsection{Ionization rates}

For a unipolar field, we define a duration-based analogue of the
Keldysh parameter~\cite{keldysh_ionization_1965} by replacing the
carrier frequency with the inverse rms field duration,
\begin{equation}
 \gamma_e=\frac{\sqrt{2I_p}}{E_{\rm pk}\sigma_t},
 \qquad
 \sigma_t=\frac{\tau_{\rm FWHM}}{\sqrt{8\ln 2}},
 \label{eq:em_keldysh}
\end{equation}
where the latter relation holds for a Gaussian field profile.
The parameter compares the characteristic tunneling time
$\sqrt{2I_p}/E_{\rm pk}$ to the field duration, distinguishing
quasistatic ($\gamma_e\ll1$) from nonadiabatic
($\gamma_e\gtrsim1$) driving.

For the adapted Yudin--Ivanov rate and the quasistatic reference,
we obtain the final ionization probability with depletion as
\begin{equation}
 P_{\rm ion}=1-\exp\left[-\int_{-\infty}^{\infty}\Gamma(t)\,dt\right].
 \label{eq:em_rate_probability}
\end{equation}
The Yudin--Ivanov prescription is evaluated at the field-maximum
phase using the actual bunch-field waveform.
The effective frequency is the positive-frequency spectral power mean
of the selected pulse component ($\omega_{\rm eff}=\bar\omega$),
\begin{equation}
\begin{aligned}
 \bar\omega&=\frac{\int_0^\infty\omega|\widetilde E(\omega)|^2\,d\omega}
 {\int_0^\infty|\widetilde E(\omega)|^2\,d\omega},\\
 \hbar\omega_{\rm eff}&=
 \begin{cases}
 0.10496~\mathrm{eV},&\text{Case 1},\\
 8.74475~\mathrm{eV},&\text{Cases 2 and 3}.
 \end{cases}
\end{aligned}
\label{eq:em_frequency}
\end{equation}
The full rate expression and its prefactor are given in the
Supplemental Material~\cite{supplemental_material}.

\end{document}

\title{Supplemental Material for ``Strong Matter--Matter Interaction Driven by Attosecond Relativistic Electron Beams''}
\author{Federico Vismarra}
\email{fvismarr@slac.stanford.edu}
\affiliation{SLAC National Accelerator Laboratory, Menlo Park, California 94025, USA}
\affiliation{Stanford PULSE Institute, SLAC National Accelerator Laboratory, Menlo Park, California 94025, USA}

\author{Veronica Guo}
\affiliation{SLAC National Accelerator Laboratory, Menlo Park, California 94025, USA}
\affiliation{Department of Applied Physics, Stanford University, Stanford, California 94305, USA}

\author{Filip Salbrink}
\affiliation{Department of Physics, Lund University, SE-221 00 Lund, Sweden}

\author{Jinseo Park}
\affiliation{SLAC National Accelerator Laboratory, Menlo Park, California 94025, USA}

\author{River Robles}
\affiliation{SLAC National Accelerator Laboratory, Menlo Park, California 94025, USA}
\affiliation{Department of Physics, Friedrich-Alexander-Universit\"at Erlangen-N\"urnberg, 91058 Erlangen, Germany}

\author{James Cryan}
\affiliation{SLAC National Accelerator Laboratory, Menlo Park, California 94025, USA}
\affiliation{Stanford PULSE Institute, SLAC National Accelerator Laboratory, Menlo Park, California 94025, USA}

\author{Jan Marcus Dahlstr\"om}
\affiliation{Department of Physics, Lund University, SE-221 00 Lund, Sweden}

\author{Agostino Marinelli}
\affiliation{SLAC National Accelerator Laboratory, Menlo Park, California 94025, USA}

\author{David Cesar}
\email{dcesar@slac.stanford.edu}
\affiliation{SLAC National Accelerator Laboratory, Menlo Park, California 94025, USA}
\maketitle

\setcounter{equation}{0}
\renewcommand{\theequation}{S\arabic{equation}}
\setcounter{figure}{0}
\renewcommand{\thefigure}{S\arabic{figure}}

\section*{S1. Three-dimensional helium calculations}

We solve the TDSE in the time-dependent configuration-interaction
singles (TDCIS) approximation~\cite{greenman_implementation_2010,bertolino_thomas-reiche-kuhn_2022}.
Writing $|\Psi(t)\rangle=\sum_\mu c_\mu(t)|\Phi_\mu\rangle$ in the basis
of the Hartree--Fock ground state and its single excitations gives
\begin{equation}
 i\dot c_\mu(t)=\sum_\nu
 \big[H^0_{\mu\nu}+E_r(r_b,t)D_{\mu\nu}\big]c_\nu(t).
 \label{eq:lund_cis_tdse}
\end{equation}
Here $H^0_{\mu\nu}$ and $D_{\mu\nu}$ are the matrix elements of the
field-free helium Hamiltonian and the length-gauge dipole operator
$z_1+z_2$, where the local $z$ axis is parallel to the electric field.
This atomic coordinate differs from the beam axis denoted by $z$
in the Letter.

\emph{Ionization from surface flux.}---For an outgoing-electron wave
packet $\psi(\mathbf r,t)$, the length-gauge probability current (in
atomic units) is
\begin{equation}
 \mathbf j_\psi=
 \frac{\psi^*\nabla\psi-\psi\nabla\psi^*}{2i}
 =\operatorname{Im}(\psi^*\nabla\psi).
 \label{eq:lund_probability_current}
\end{equation}
Summing the channel currents, including spin, gives the total current
$\mathbf j$. We integrate its outward component over a sphere of
radius $R_0$ outside the ionic core and then over time,
\begin{equation}
\begin{aligned}
 J(R_0,t)&=R_0^2\!\int d\Omega\,\hat{\mathbf r}\cdot
                       \mathbf j(R_0\hat{\mathbf r},t),\\
 P_{\rm ion}^{\rm flux}(R_0,t)&=\int_{-\infty}^t J(R_0,t')\,dt'.
\end{aligned}
\label{eq:lund_surface_flux}
\end{equation}
We sum the radial flux over the photoelectron partial waves.
The flux peaks after the field maximum because the outgoing wave
packet takes time to reach $R_0$.

\emph{Population dynamics.}---After the pulse, projection onto the
field-free CIS ground state $|g\rangle$ and excited bound states
$|n\rangle$ provides an independent ionization yield,
\begin{equation}
\begin{aligned}
 P_g&=|\langle g|\Psi(t_f)\rangle|^2,\\
 P_R&=\sum_{n\in\mathrm{excited\ bound}}|\langle n|\Psi(t_f)\rangle|^2,\\
 P_{\rm ion}&=1-P_g-P_R.
\end{aligned}
\label{eq:lund_populations}
\end{equation}
For the isolated spike (Case~3), the final ionization yield agrees
with the late-time integrated flux. Figures~3(c) and 4(a) of the
Letter show $P_{\rm ion}$ and the total excited bound-state
population $P_R$, respectively.

\begin{figure}[htb]
 \centering
 \includegraphics[width=0.70\linewidth]{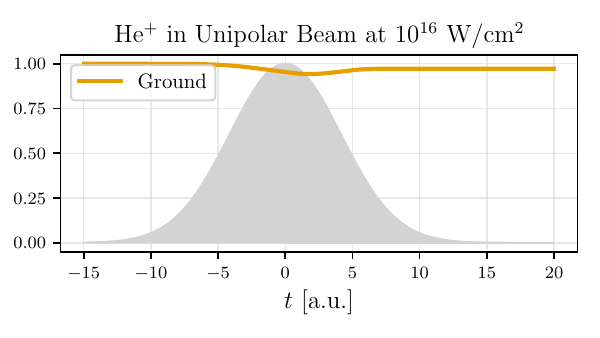}
 \caption{Time-dependent $1s$ population of an initially ground-state
 $\mathrm{He}^+$ ion exposed to the isolated 100-as spike at an equivalent
 peak intensity of $10^{16}$~W/cm$^2$. Shading shows the pulse profile on
 an arbitrary scale.}
 \label{fig:lund_helium}
\end{figure}

At $10^{16}$~W/cm$^2$, the neutral-helium calculation for the
isolated 100-as spike gives $P_g=0.287$, $P_R=0.009$, and
$P_{\rm ion}=0.704$. In a separate TDSE calculation, an initially
ground-state $\mathrm{He}^+$ ion exposed to the full spike retains
approximately $97\%$ of its $1s$ population [Fig.~\ref{fig:lund_helium}].
The depletion of this prepared ion is therefore approximately $3\%$,
consistent with weak sequential removal of the second electron under
these conditions. Correlated double ionization lies outside the CIS
basis.

\section*{S2. Collective fields of a statistical ensemble of electrons}

\emph{Fourier-space fields and form factor.}---We use the
single-electron transverse Fourier-space field
$\mathbf E_{\perp,1}(\mathbf k,\omega)$ defined in the End Matter
of the Letter (Lorenz gauge, Gaussian units). We write $N=N_e$
for the number of electrons in the bunch and use $\mathbf r_b$ for
the transverse position of the atom relative to the bunch axis.
For a realization $h$ of a beam containing $N$ electrons
with independently and identically distributed positions
$\mathbf r_{0,j}^{(h)}$, the transverse field is
\begin{equation}
 \mathbf E_{\perp,h}(\mathbf k,\omega)
 =\mathbf E_{\perp,1}(\mathbf k,\omega)
 \sum_{j=1}^N e^{-i\mathbf k\cdot\mathbf r_{0,j}^{(h)}}.
 \label{eq:sm_total_field}
\end{equation}
Defining the bunch form factor
$F(\mathbf k)=\langle e^{-i\mathbf k\cdot\mathbf r_0}\rangle$
gives the ensemble average
\begin{equation}
 \langle\mathbf E_\perp(\mathbf k,\omega)\rangle
 =N F(\mathbf k)\mathbf E_{\perp,1}(\mathbf k,\omega).
 \label{eq:sm_mean_field}
\end{equation}
For a separable charge distribution
$\rho(\mathbf x)=\rho_z(z)\rho_\perp(\mathbf x_\perp)$, the form factor
factorizes as $F(\mathbf k)=F_z(k_z)F_\perp(\mathbf k_\perp)$.
Independence of the sampled electron positions yields
\begin{equation}
 \left\langle\left|\sum_{j=1}^{N}
 e^{-i\mathbf k\cdot\mathbf r_{0,j}^{(h)}}\right|^2\right\rangle
 =N+N(N-1)|F(\mathbf k)|^2.
 \label{eq:sm_second_moment}
\end{equation}
Subtracting the squared mean and normalizing by it gives the relative
rms fluctuation reported in the End Matter,
\begin{equation}
 V(\mathbf k)=\sqrt{\frac{1-|F(\mathbf k)|^2}{N|F(\mathbf k)|^2}}.
 \label{eq:sm_form_factor_variance}
\end{equation}
For a round Gaussian bunch,
$F(\mathbf k)=\exp[-(\sigma_r^2k_\perp^2+\sigma_z^2k_z^2)/2]$.
The form factor approaches unity for $k_\perp\sigma_r\ll1$ and
$|k_z|\sigma_z\ll1$. More generally, the mean exceeds the rms
fluctuation when $N|F|^2\gg1-|F|^2$.

\emph{Fields at the atomic position.}---To evaluate the transverse
field at an atom, we inverse Fourier transform over the transverse
wave vector, retaining $k_z$ and $\omega$. Defining
$\mathbf s_j^{(h)}=\mathbf r_b-\mathbf r_{0\perp,j}^{(h)}$
as the vector from projectile $j$ to the atom
($\mathbf s_j^{(h)}=-\mathbf r_{b,j}$ in the convention of the Letter) and
$\hat{\mathbf s}_j^{(h)}=\mathbf s_j^{(h)}/|\mathbf s_j^{(h)}|$,
we obtain the mixed-representation field
\begin{equation}
\begin{aligned}
 \mathbf E_h(\mathbf r_b,k_z,\omega)
 &=-\frac{2e\alpha(k_z,\omega)}{\epsilon(\omega)}
 \delta(\omega-k_zv)\\
 &\quad\times\sum_{j=1}^{N} K_1\!\left(\alpha(k_z,\omega)
 |\mathbf s_j^{(h)}|\right)
 e^{-ik_z z_{0,j}^{(h)}}\hat{\mathbf s}_j^{(h)},\\
 \alpha^2(k_z,\omega)&=k_z^2-\epsilon(\omega)\frac{\omega^2}{c^2}.
\end{aligned}
\label{eq:mixed_total_field}
\end{equation}
The modified Bessel function $K_1$ weights the contribution of each
electron according to its transverse separation from the atom.
The longitudinal phases can cancel in the ensemble mean when
$|k_z|\sigma_z\gtrsim1$ for a Gaussian bunch. The delta function
selects $k_z=\omega/v$ when the remaining longitudinal transform is
performed to obtain the temporal Fourier field at the atom.

The real-space, frequency-resolved relative rms fluctuation is then
\begin{equation}
 V(\mathbf r_b,\omega)=
 \left[\frac{\langle|\widetilde{\mathbf E}_h(\mathbf r_b,\omega)|^2\rangle}
 {|\langle\widetilde{\mathbf E}_h(\mathbf r_b,\omega)\rangle|^2}
 -1\right]^{1/2}.
 \label{eq:sm_real_space_variance}
\end{equation}
Equation~\eqref{eq:sm_real_space_variance} gives the transverse
fluctuations in Eq.~(3) and Fig.~2(c) of the Letter. The field moments
are evaluated at a fixed atomic position after the transverse
Fourier transform. The second moment includes both transverse components.
For Fig.~2(c), we exclude projectile--atom separations
$|\mathbf s_j^{(h)}|<50$~pm in both moments. This cutoff regularizes
the short-distance contribution to the second moment.

For Case~2, the coincident Gaussian pedestal and spike contribute to
the longitudinal form factor with weights given by their charge
fractions. At $k_z=\omega/v$,
\[
 F_z(\omega/v)=
 \frac{Q_p e^{-\omega^2\sigma_{t,p}^2/2}
       +Q_s e^{-\omega^2\sigma_{t,s}^2/2}}{Q_p+Q_s},
 \qquad Q_j=\sqrt{2\pi}\,I_{{\rm pk},j}\sigma_{t,j}
 \quad(j=p,s).
\]
The $30\%$ and $70\%$ fractions in the caption of Fig.~2 of the Letter
refer to the peak current. At $r_b=1.585\,\sigma_r$, the relative rms
fluctuations are approximately $0.47\%$, $0.56\%$, and $3.19\%$
at $\hbar\omega=1$, $8.74$, and $30$~eV, respectively.

\emph{Current-slice approximation.}---In vacuum, the time-domain
transverse field of a single relativistic electron in Gaussian units is
\begin{equation}
 \mathbf E_\perp(\mathbf s,z,t)
 =-\frac{e\gamma_b\mathbf s}
 {[s^2+\gamma_b^2(z-z_0-vt)^2]^{3/2}},
 \label{eq:sm_single_time_field}
\end{equation}
where $\gamma_b=(1-v^2/c^2)^{-1/2}$. The field is concentrated over
longitudinal separations $|z-z_0-vt|\sim s/\gamma_b$.
For $\sigma_r/\gamma_b\ll\sigma_z$, near the transverse field maximum,
the longitudinal density changes weakly across this interval.
Integrating over a round Gaussian transverse distribution gives the
signed radial field in Gaussian units,
\begin{equation}
 \langle E_r^{\rm signed}(r_b,z,t)\rangle
 =-\frac{2I(z,t)}{v r_b}
 \left[1-\exp\left(-\frac{r_b^2}{2\sigma_r^2}\right)\right],
 \label{eq:sm_signed_slice_field}
\end{equation}
where $I(z,t)$ is the magnitude of the bunch current. The minus sign
indicates the inward field of an electron bunch. Its magnitude in SI
units, with $v\simeq c$, is Eq.~(8) of the Letter.

\section*{S3. Virtual photons and the Dyson expansion}

\emph{Spectral fields.}---For a Gaussian current profile of rms
field duration $\sigma_t$ and bunch-charge magnitude $Q$,
\begin{equation}
 I(t)=\frac{Q}{\sqrt{2\pi}\sigma_t}
 \exp\left(-\frac{t^2}{2\sigma_t^2}\right),
 \qquad \tau_{\rm FWHM}=\sqrt{8\ln2}\,\sigma_t .
 \label{eq:sm_current}
\end{equation}
In the frequency-resolved slice limit $\omega r_b\ll\gamma_b v$,
with $v\simeq c$, the symmetric temporal Fourier transform of the
radial field magnitude in Eq.~(8) of the Letter is
\begin{equation}
 \langle\tilde E_r(r_b,\omega)\rangle
 =\frac{Q}{(2\pi)^{3/2}\epsilon_0 c r_b}
 \exp\left(-\frac{\omega^2\sigma_t^2}{2}\right)
 \left[1-\exp\left(-\frac{r_b^2}{2\sigma_r^2}\right)\right].
 \label{eq:sm_slice_spectrum}
\end{equation}
The Fourier convention here is
$\tilde E(\omega)=(2\pi)^{-1/2}\int E(t)e^{i\omega t}\,dt$.
The squared mean-field spectrum therefore scales as
$Q^2\exp(-\omega^2\sigma_t^2)$, with a characteristic cutoff
$\omega\sim\sigma_t^{-1}$ for each Gaussian component.
For the mixed waveform in Fig.~2(b) of the Letter, we sum the two
spectral field amplitudes before taking the squared modulus.

\begin{figure}[htb!]
 \centering
 \includegraphics[width=0.75\linewidth]{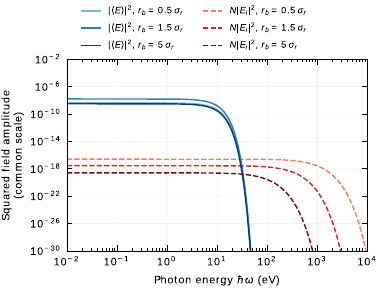}
 \caption{Comparison of the squared ensemble-mean transverse field
 (solid blue) with $N$ times the squared field of one reference electron
 traveling on the beam axis (dashed red), evaluated at transverse atomic
 positions for a 10-GeV beam with 2~nC of bunch charge,
 $\sigma_r=14.1~\mu\mathrm{m}$ and $\sigma_z=30$~nm. The curves intersect
 at $28.6$, $31.2$, and $31.7$~eV for $r_b/\sigma_r=0.5$, $1.5$, and $5$,
 respectively. All curves use the same spectral-field normalization.}
 \label{fig:mean_vs_Ne_spectra}
\end{figure}

For a separate illustrative Gaussian bunch, Fig.~\ref{fig:mean_vs_Ne_spectra}
compares the squared mean field with $N|\tilde E_{r,1}|^2$ for a
reference electron traveling on the beam axis. The intersections
refer only to this comparison. The fluctuation calculation for Case~2
in Fig.~2(c) of the Letter averages over the transverse distribution
of the projectiles.

\emph{Equivalent-photon description.}---For a transverse field in the
ultrarelativistic limit, the positive-frequency spectral fluence
divided by $\hbar\omega$ gives the local ensemble-averaged equivalent-photon
density
\begin{equation}
 \frac{d^3 n_\gamma}{d\omega\,d^2r_b}
 \simeq\frac{2\epsilon_0c}{\hbar\omega}
 \left\langle|\widetilde{\mathbf E}_{\perp,h}(\mathbf r_b,\omega)|^2\right\rangle,
 \qquad \omega>0.
 \label{eq:sm_total_photons}
\end{equation}
To obtain the coherent contribution, we replace the second moment in
Eq.~\eqref{eq:sm_total_photons} by the squared magnitude of the ensemble
mean. Cylindrical symmetry makes this mean field radial, giving
$|\langle\tilde E_r(r_b,\omega)\rangle|^2$. The remaining contribution
is proportional to the field variance. Integrating the corresponding
single-projectile photon density over distant impact parameters
defines $dn_{\gamma,j}/d\omega$. The first-order single-projectile
ionization cross section is then
\begin{equation}
 \frac{d\sigma_j}{d\omega}=\frac{dn_{\gamma,j}}{d\omega}
 \sigma_{\rm PE}(\omega),
 \label{eq:sm_scattering_cross_section}
\end{equation}
as in Eq.~(7) of the Letter. The finite-$\gamma_b$ spectral field
rather than its local-slice limit is required for the integration
at large impact parameters.

\emph{Matched-target first-order comparison.}---For the 1D soft-core
target defined in the End Matter, we evaluate the impact-parameter-dependent
CII probability of Kim \emph{et al.}~\cite{kim_coherent_2026}
using their Eqs.~(A10) and (A11). We replace the three-dimensional helium
dipole and angular integration by the field-aligned strengths
$|\langle n|x|1g\rangle|^2$ of the positive-energy box states and count
one active electron. The beam retains the published finite-$\gamma_b$
transverse kernel. In the Weizs\"acker--Williams calculation, we sum
the projectile fields coherently, square the mean spectral field,
and fold its photon fluence with the photoionization response of
the same target. In the Dyson calculation, we integrate the corresponding
mean field in time and sum $|\langle n|\hat U_{(1)}|1g\rangle|^2$ over
the same continuum. The three calculations in Fig.~5 of the Letter
(End Matter) use the same finite-$\gamma_b$ field. For Case~3 at
$r_b=1.585\,\sigma_r$ they give $P_{\rm ion}=1.498\times10^{-3}$.
The current-slice field used in Fig.~3(c) of the Letter gives
$1.614\times10^{-3}$ at the same radius, as shown by the dashed
curve in Fig.~5.

\emph{Second-order comparison.}---For Fig.~3(c) of the Letter, we
retain the first two interaction terms in Eq.~(6) of the Letter.
We add the first- and second-order amplitudes before evaluating the
continuum probability, including probability absorbed at the grid
boundaries. For the isolated spike at $E_{\rm pk}=0.25$~a.u.,
including the second-order amplitude increases the predicted yield
from $0.16\%$ to $3.7\%$. The full 1D TDSE gives $9.8\%$.

\section*{S4. Ionization rates}

As discussed in the main text, we adapt the nonadiabatic Yudin--Ivanov
(YI) ionization rate~\cite{yudin_nonadiabatic_2001} to the unipolar
collective field of a relativistic electron bunch. This provides a
rate-based description for semiclassical simulations, despite the
history dependence of the underlying quantum dynamics
\cite{ivanov_instantaneous_2018}.

The YI approach estimates sub-cycle ionization rates through a
saddle-point treatment of the strong-field approximation. Since a
unipolar transient has no carrier frequency, we use a laser half-cycle
with effective frequency $\omega_{\rm eff}$ to approximate its
nonadiabatic response. We evaluate Eq.~(17) of
Ref.~\cite{yudin_nonadiabatic_2001} at the field-maximum phase
$\theta=0$ and replace the laser envelope by the instantaneous local
bunch-field magnitude. In atomic units,
\begin{equation}
\begin{aligned}
 F(t)&=|E_{\rm loc}(t)|,\qquad
 \gamma(t)=\frac{\omega_{\rm eff}\sqrt{2I_p}}{F(t)},\\
 \Gamma_{\rm YI}(t)&=\mathcal N(t)
 e^{-F(t)^2\Phi(\gamma,0)/\omega_{\rm eff}^3},\\
 \Phi(\gamma,0)&=(\gamma^2+\tfrac12)\operatorname{asinh}\gamma
 -\tfrac12\gamma\sqrt{1+\gamma^2}.
\end{aligned}
\label{eq:em_yi}
\end{equation}
The instantaneous $\gamma(t)$ entering the rate uses
$\omega_{\rm eff}$. The duration-based $\gamma_e$ in the Letter
instead characterizes a pulse using its rms field duration and peak
field. We retain the prefactor of Eq.~(18) of
Ref.~\cite{yudin_nonadiabatic_2001}. With $Z=1$, $l=m=0$,
$n^*=1/\sqrt{2I_p}$, and $l^*=n^*-1$, it reads
\[
\begin{aligned}
 \mathcal N(t)&=A_{n^*,l^*}\,I_p
 \left[\frac{3\kappa(\gamma)}{\gamma^3}\right]^{1/2}
 (1+\gamma^2)^{3/4} A_0(\omega_{\rm eff},\gamma)
 \left[\frac{2(2I_p)^{3/2}}{F(t)}\right]^{2n^*-1},\\
 \kappa(\gamma)&=\operatorname{asinh}\gamma
 -\frac{\gamma}{\sqrt{1+\gamma^2}}.
\end{aligned}
\]
Here $\gamma=\gamma(t)$, $A_{n^*,l^*}$ is the coefficient in
Eq.~(2) of Ref.~\cite{yudin_nonadiabatic_2001}, and $A_0$ includes
the full Perelomov--Popov--Terent'ev channel sum for $m=0$.
We count one active electron in the YI calculation.

The effective frequency $\omega_{\rm eff}$ is the positive-frequency
spectral power mean defined in the End Matter of the Letter.
For a single Gaussian component, Eq.~\eqref{eq:sm_slice_spectrum}
gives $\omega_{\rm eff}=1/(\sqrt{\pi}\sigma_t)$ and
$\gamma(0)=\gamma_e/\sqrt{\pi}$ at the pulse maximum.
We use the pedestal spectrum for Case~1 and the isolated-spike spectrum
for Cases~2 and 3. This prescription assumes that the attosecond
component controls the nonadiabatic correction in the mixed waveform.
In all cases, the rate is evaluated on the full temporal waveform
without introducing a carrier oscillation.

The final ionization probability, including ground-state depletion, is
\begin{equation}
 P_{\rm ion}=1-\exp\left[-\int_{-\infty}^{\infty}\Gamma(t)\,dt\right].
 \label{eq:em_rate_probability}
\end{equation}
We use the same depletion prescription for the quasistatic ADK+OBI
comparison. Specifically, we implement the helium rate in
Eqs.~(B3)--(B5) of Kim \emph{et al.}~\cite{kim_coherent_2026},
based on Ref.~\cite{remme_phenomenological_2025}, with
$I_p=0.904$~a.u. and the switch at $F=0.42$~a.u. We use
Eq.~(B4) as printed, without an additional multiplicity factor.
All three reference fields in Fig.~2 of the Letter lie below
the switch. No rate coefficients are fitted to the TDSE results.

\section*{S5. Radial dependence of ionization}

The bunch current density peaks on axis, where the mean transverse
field vanishes. For the Gaussian beam of Eq.~\eqref{eq:sm_signed_slice_field},
the local peak field at $r_b=\sqrt{x^2+y^2}$ is
\begin{equation}
 E_{\rm pk}(r_b)=E_{\rm max}\frac{g(r_b/\sigma_r)}{g(u_*)},
 \qquad g(u)=\frac{1-e^{-u^2/2}}{u},\qquad g(0)=0,
 \label{eq:sm_radial_ionization_field}
\end{equation}
where $u_*=1.5852$ maximizes $g$ and $\sigma_r=14.14~\mu\mathrm{m}$.
We use $E_{\rm max}=0.125$~a.u. for Case~1 and $0.25$~a.u. for
Cases~2 and~3. At fixed waveform, the local peak field selects a
point on the intensity scan of Fig.~3 of the Letter through
$\mathcal I_0(r_b)=\epsilon_0 c E_{\rm pk}^2(r_b)/2$.
We interpolate the 1D TDSE probability as a function of peak field
using shape-preserving cubic polynomials. For both rate
models, we integrate over the full local waveform using
Eq.~\eqref{eq:em_rate_probability}.

\begin{figure}[htbp!]
 \centering
 \includegraphics[width=\linewidth]{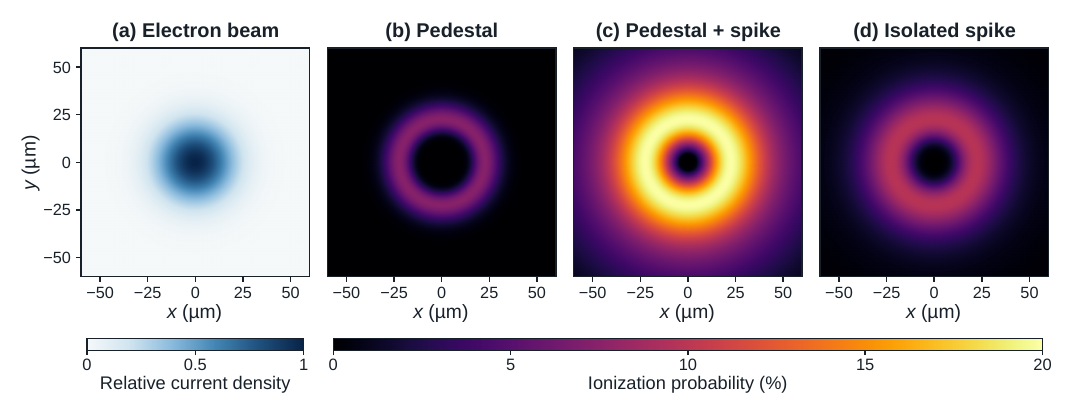}
 \caption{Transverse profiles of (a) the normalized electron-bunch
 current density and (b)--(d) the local ionization probability from the
 helium-calibrated 1D TDSE for the $8.33$-fs pedestal, the pedestal
 with a $100$-as spike, and the isolated $100$-as spike, respectively.
 Panels (b)--(d) share a linear color scale.}
 \label{fig:sm_ionization_annuli}
\end{figure}

The TDSE predicts an ionization maximum on a ring of radius
$u_*\sigma_r=22.4~\mu\mathrm{m}$ in all three cases
[Fig.~\ref{fig:sm_ionization_annuli}]. For the pedestal alone, the
peak probability is $7.4\%$ and the radial full width at half maximum
(FWHM) is $13.0~\mu\mathrm{m}$. At fixed $E_{\rm max}=0.25$~a.u., the
mixed pulse (Case~2) produces a broader ring than the isolated spike
(Case~3). The radial FWHMs are $30.9$ and
$23.3~\mu\mathrm{m}$, and the peak probabilities are $20.0\%$
and $9.8\%$, respectively.

\begin{figure}[htbp!]
 \centering
 \includegraphics[width=\linewidth]{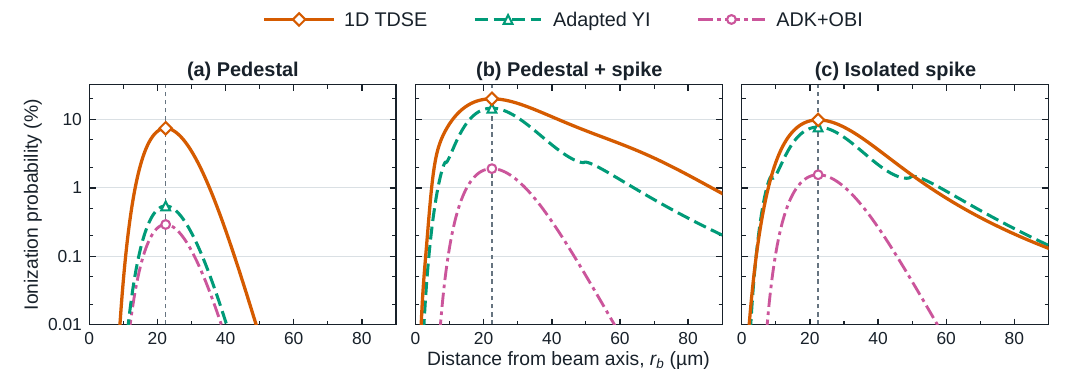}
 \caption{Radial ionization probabilities for Cases~1--3 from the
 1D TDSE, the adapted Yudin--Ivanov (YI) rate, and ADK+OBI.
 Symbols mark the probabilities at the transverse field maximum
 (vertical dashed lines). The probability axis is logarithmic.}
 \label{fig:sm_radial_rates}
\end{figure}

For the pedestal alone, both rate models reproduce the radial FWHM
to within $10\%$ but underestimate the peak probability by more than
an order of magnitude [Fig.~\ref{fig:sm_radial_rates}(a)].
For Cases~2 and~3, the adapted YI rate predicts both peak probabilities
and widths closer to the 1D TDSE values than ADK+OBI
[Fig.~\ref{fig:sm_radial_rates}(b),(c)]. The respective FWHMs are
$20.4$ and $19.9~\mu\mathrm{m}$ for YI and approximately
$17.8~\mu\mathrm{m}$ for ADK+OBI in both cases. From Case~3 to Case~2, the width
increases by $7.6~\mu\mathrm{m}$ in the TDSE calculation but changes
by less than $1~\mu\mathrm{m}$ in either rate model.

For an initially uniform neutral gas of density $n_0$, the local
density of singly charged ions immediately after the pulse is
$n_i(r_b)=n_0 P_{\rm ion}(r_b)$. This relation describes the initial
ion distribution produced by the collective field. The maps exclude
individual projectile collisions and subsequent plasma evolution. Near the beam
axis, the vanishing mean field limits the applicability of the
collective description [Fig.~2(c) of the Letter].

\bibliography{PRL_references}